\documentclass[runningheads]{llncs}

\usepackage[T1]{fontenc}
\usepackage{amsmath,amssymb}
\usepackage{graphicx}
\usepackage{booktabs}  
\usepackage[ruled,vlined,linesnumbered]{algorithm2e}
\usepackage{hyperref}
\usepackage{color}

\newcommand{\proofidea}{\noindent\emph{Proof idea.}\ }

\begin{document}

\title{Everyone Learns, No One Experiments: Free-Riding in Collaborative Data Acquisition}
\titlerunning{Everyone Learns, No One Experiments: Free-Riding in Collaborative Data Acquisition}

\author{Riya Sultana}
\authorrunning{R. Sultana}
\institute{Indian Institute of technology Bombay}

\maketitle

\begin{abstract}
Firms increasingly pool data to estimate models that none of them could estimate as well alone. We study a consortium in which each firm divides its operating capacity between regular, revenue-generating operation and controlled experiments whose data are pooled into a shared estimate. We measure the quality of the pooled estimate with the D-optimal criterion of experimental design, so that the value of a firm's experiments depends on what the other firms already explore. Because the pooled estimate benefits every member while each firm bears the revenue cost of its own experiments, firms have an incentive to free-ride. We show that the resulting game has a simple structure: its equilibria are the solutions of a single convex optimization problem, they all lead to the same pooled estimate, and they are reached by simple decentralized adjustment dynamics. Free-riding has a sharp consequence: however many firms join, the total revenue they give up for experimentation at equilibrium stays below a fixed cap, so the gap to the best achievable estimate can grow in proportion to the number of firms. We then propose a payment that rewards each firm for the information it adds for the others. Each firm can compute it locally, it restores efficient experimentation, and it always costs less than the value it creates. In a computational study with up to 32 firms, the payment reduces the estimation error bound of the equilibrium by a factor of three.

\end{abstract}

\section{Introduction}

Many operational decisions rely on statistical models whose parameters must be estimated from data: demand models for pricing and assortment, response models for promotions, or failure models for maintenance. Data that identify such models are often costly to obtain. In pricing, for instance, informative data come from deliberate experimentation, such as randomized price or promotion tests, and every unit of capacity devoted to an experiment is a unit not operated at its revenue-maximizing setting~\cite{besbes2009dynamic,denboer2015dynamic,kohavi2020trustworthy}. When several firms face the same underlying model, they can share this cost by pooling their data in a consortium, a data-sharing agreement or a common platform, so that the pooled estimate is available to all members~\cite{bergemann2019markets}.

Pooling creates an incentive problem. The pooled estimate is a \emph{public good}: once a firm's experimental data enter it, every member benefits, regardless of who paid for the experiments. Each firm, however, bears the full revenue cost of its own experiments. It is classical that voluntary contributions to a public good are insufficient~\cite{bergstrom1986private}, since each contributor weighs the full private cost against only its own share of the benefit; in the context of learning, the same free-riding effect is well known from the literature on strategic experimentation~\cite{bolton1999strategic,keller2005strategic}. Each firm therefore prefers that the others experiment.

Data contributions differ from a standard public good in one important respect: they are not interchangeable. Experiments that vary the same features as those already explored by the consortium add little information, whereas experiments that vary complementary features can substantially reduce the remaining uncertainty. If one firm's tests mostly vary prices and another firm's tests mostly vary promotions, the two data sets inform different parameters, while two firms that both vary prices duplicate each other. The value of a contribution therefore depends on the \emph{design} of the firm's experiments and on the contributions of all other firms. We capture this dependence with the Fisher information matrix and value the pooled estimate with the D-optimal criterion of experimental design~\cite{pukelsheim2006optimal,chaloner1995bayesian}, which measures how small the region of remaining uncertainty about the parameters is.

From an operations-research perspective, the resulting problem is a decentralized resource-allocation problem with a shared and non-separable objective. Each firm divides one unit of capacity between a private use with linear value and a contribution to a common output. The common output is not a sum of scalar contributions: the value of each contribution depends on all the others. We address three questions for this class of problems: (i) what the equilibria look like and whether they can be computed in a decentralized way; (ii) how large the efficiency loss due to free-riding can be; and (iii) which payments restore efficiency at a bounded cost.

\paragraph{Contributions.}
Our main contributions are as follows.
\begin{enumerate}
\item \textbf{Equilibrium structure.} The equilibria of the game are exactly the solutions of a single convex optimization problem. Several equilibrium allocations may exist, but they all lead to the same pooled estimate and the same social welfare (Theorem~\ref{thm:potential}). A simple decentralized procedure, in which firms take turns adjusting their own experimentation, converges to equilibrium (Theorem~\ref{thm:br}).
\item \textbf{Who experiments.} A firm experiments only when its data are informative in the directions where the pooled estimate is still most uncertain, relative to the revenue it would forgo (Proposition~\ref{prop:who}). It is not necessarily the largest firm that experiments.
\item \textbf{Free-riding cap.} At equilibrium, the total revenue the consortium gives up for experimentation is capped by a constant that depends on the number of estimated parameters and on the value of information, but \emph{not} on the number of firms. At a social optimum, the corresponding upper bound is $n$ times larger, so the optimal sacrifice can grow linearly with the number of firms (Theorem~\ref{thm:freeride}); our computational study shows that it does so in the tested instances.
\item \textbf{Price of anarchy.} As a consequence, the estimation error at equilibrium can exceed the optimal one by a factor that grows with the number of firms $n$: it is at most $e\,n$, and a factor $n$ is attained (Theorem~\ref{thm:poa}).
\item \textbf{Efficiency-restoring payment.} We propose a payment that rewards each firm for the information it adds for the others. Each firm computes it from the pooled estimate and its own design, without knowing the others' designs. Under this payment the equilibria are the social optima, and the total payment is always less than the value of the information it generates (Theorem~\ref{thm:mech}).
\item \textbf{Computational study.} Experiments with up to 32 heterogeneous firms confirm that equilibrium experimentation stays bounded as the consortium grows, while the gap in estimation quality increases with $n$. The payment reduces the estimation error bound of the equilibrium by a factor of three at $n=32$, and it outperforms a uniform allocation that sacrifices the same revenue.
\end{enumerate}

\paragraph{Positioning.} Several of our tools are classical: games in which all players share a common concave term are potential games~\cite{monderer1996potential}, and paying agents their marginal contribution is the idea behind Groves transfers and the wonderful-life utility~\cite{groves1973incentives,wolpert2001optimal}. What is new is the role played by the \emph{multidimensional} nature of information. It explains why the pooled estimate is unique even when the equilibrium allocation is not; why equilibrium experimentation is capped by the number of estimated parameters rather than by the number of firms, a property with no counterpart for scalar public goods; and why each firm can compute its payment without knowing the others' designs. General efficiency bounds such as those for valid-utility games~\cite{vetta2002nash} do not apply here, because in a public-goods game a firm keeps only a $1/n$ share of the value it creates. Our bound follows instead from the free-riding cap, and it holds whatever the designs, revenues and value of information.

\paragraph{Organization.}
Section~\ref{sec:related} reviews related work. Section~\ref{sec:model} introduces the model. Section~\ref{sec:equilibrium} characterizes the equilibria, and Section~\ref{sec:poa} quantifies the loss due to free-riding. Section~\ref{sec:mechanism} presents the payment, Section~\ref{sec:experiments} reports the computational study, Section~\ref{sec:discussion} discusses managerial implications and limitations, and Section~\ref{sec:conclusion} concludes. In the main text, each result is followed by a short proof idea; the full proofs are given in Appendix~\ref{app:proofs}.

\section{Related Work}\label{sec:related}

\paragraph{Public goods and strategic experimentation.} Under-provision of public goods by voluntary contribution is classical~\cite{bergstrom1986private}. In dynamic learning problems, free-riding on the information generated by others has been studied as strategic experimentation in bandit models~\cite{bolton1999strategic,keller2005strategic}. These works focus on the timing of experimentation about a scalar unknown; we study a static allocation in which information is multidimensional, so that the \emph{direction} of each contribution matters, and we quantify the efficiency loss and design a corrective payment.

\paragraph{Efficiency of equilibria.} The price of anarchy quantifies the efficiency loss of equilibria relative to the social optimum~\cite{koutsoupias1999worst,roughgarden2015intrinsic}. Vetta's analysis of valid-utility games with submodular welfare~\cite{vetta2002nash} is closest in spirit to our efficiency analysis, but there the agents' private utilities already include their marginal contribution, which is exactly what fails in a public-goods setting.

\paragraph{Potential games and decentralized optimization.} Potential games~\cite{monderer1996potential} are a standard tool for designing distributed decision rules with convergence guarantees~\cite{marden2009cooperative}, and concave games admit general existence and uniqueness results~\cite{rosen1965existence}. The specific structure of our shared output is what drives both the free-riding cap and the price-of-anarchy bound.

\paragraph{Mechanisms for externalities.} Groves transfers~\cite{groves1973incentives} and the ``wonderful life'' utility of collective intelligence~\cite{wolpert2001optimal} pay agents their marginal contribution to the collective objective. Varian's compensation mechanisms~\cite{varian1994solution} address externalities under complete information, and budget balance is known to be impossible in general for Groves schemes~\cite{green1977characterization}. We instantiate the marginal-contribution idea for the D-optimal criterion and bound its cost using a diminishing-returns (submodularity) property of that criterion~\cite{bian2017guaranteed}.

\paragraph{Experimental design, learning and data pooling.} Choosing experiments to maximize the D-optimal criterion is a classical problem of optimal experimental design~\cite{pukelsheim2006optimal}; in the Bayesian linear model it is equivalent to maximizing the expected information gain~\cite{lindley1956measure,chaloner1995bayesian}, and a well-known convex relaxation exists~\cite{joshi2009sensor,boyd2004convex}. Our social optimum is a D-optimal design problem with a linear resource cost; our contribution is its strategic, decentralized counterpart. Learning model parameters through experimentation is central to dynamic pricing~\cite{besbes2009dynamic,denboer2015dynamic} and to online controlled experiments~\cite{kohavi2020trustworthy}, typically from the viewpoint of a single firm. Markets for data and information~\cite{bergemann2019markets} and federated learning~\cite{mcmahan2017communication} study how information held by several parties can be traded or combined; we focus on the incentive to \emph{generate} costly data when the result is shared.

\section{The Data-Pooling Game}
\label{sec:model}

\subsection{Background: Measuring the Quality of an Estimate}
\label{sec:prelim}

We recall the few notions we need; see~\cite{kay1993estimation,pukelsheim2006optimal} for details. Let $\theta\in\mathbb{R}^d$ be an unknown parameter vector, for instance the $d$ coefficients of a demand model. The \emph{Fisher information matrix} (FIM) $J$ of a data set summarizes how much the data reveal about $\theta$. Its inverse is the \emph{Cram\'er--Rao bound} (CRB): no unbiased estimator can have an error covariance smaller than $J^{-1}$. In a linear regression model, an observation taken at covariate vector $x$ with noise variance $\sigma^2$ contributes $xx^\top/\sigma^2$ to the FIM: information is obtained only along the directions in which the covariates are varied.

Two properties make the FIM convenient for a consortium. First, it is \emph{additive}: the FIM of independent data sets is the sum of their FIMs. In particular, a firm that runs only a fraction of its possible experiments collects that fraction of the information. Second, it has a \emph{geometric} reading: the CRB defines an uncertainty ellipsoid around the estimate. Its short axes are directions in which $\theta$ is well known, and its long axes are directions of large remaining uncertainty.

To compare FIMs with a single number, we use the D-optimal criterion $\log\det J$ of experimental design~\cite{pukelsheim2006optimal}. A larger value means a smaller uncertainty ellipsoid: up to a constant, $\log\det J$ is minus twice the logarithm of its volume. The criterion is concave, which makes the game below tractable, and it does not depend on the units in which $\theta$ is measured. In the Bayesian linear-Gaussian model, its increase equals twice the expected information gain of the experiments, measured in nats~\cite{lindley1956measure,chaloner1995bayesian}.

\subsection{Model}
\begin{figure}[t]
  \centering
  \includegraphics[width=\textwidth]{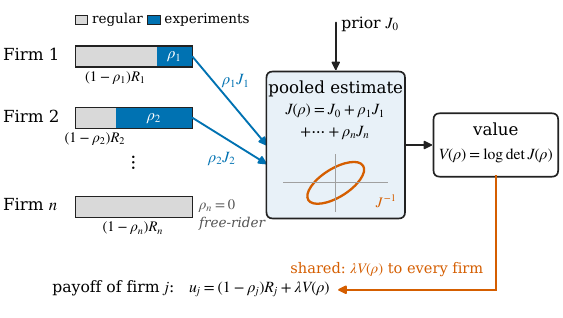}
  \caption{The data-pooling game. Each firm splits one unit of capacity between
  regular operation, which earns the private revenue $(1-\rho_j)R_j$, and
  experiments, which add $\rho_j J_j$ to the pooled Fisher information $J(\rho)$.
  The pooled estimate, valued by $V(\rho)=\log\det J(\rho)$ (equivalently, by the
  volume of the uncertainty ellipsoid $J^{-1}$), is shared with every member, so
  each firm receives $\lambda V(\rho)$ whether or not it experiments; firm $n$
  free-rides.}
  \label{fig:model}
\end{figure}

\paragraph{Consortium.} A consortium $\mathcal{N}=\{1,\dots,n\}$ of firms wishes to estimate a common parameter vector $\theta\in\mathbb{R}^d$, for instance the coefficients of a demand model that describes how sales respond to $d$ marketing variables such as price and promotion. Each firm $j$ controls one unit of capacity per period (stores, customer traffic, or production runs) and chooses a fraction $\rho_j\in[0,1]$ of it to devote to controlled experiments; the remaining fraction $1-\rho_j$ is operated regularly. Fig.~\ref{fig:model} summarizes the model.
\paragraph{Information.} If firm $j$ devoted its whole capacity to experiments, its data would carry a FIM $J_j$ about $\theta$. Observations from different firms are independent, so information scales with the experimentation fraction and adds across firms. With a prior FIM $J_0$, which summarizes historical or public data, the pooled FIM is
\begin{equation}
J(\rho) \;=\; J_0 + \sum_{k\in\mathcal{N}} \rho_k J_k ,
\label{eq:fim}
\end{equation}
and we value the pooled estimate with the D-optimal criterion
\begin{equation}
V(\rho) \;=\; \log\det J(\rho).
\label{eq:value}
\end{equation}
\paragraph{Standing assumptions.} Throughout, the prior information is positive definite, $J_0\succ 0$, and each firm's information matrix is positive semidefinite, $J_j\succeq 0$ for all $j\in\mathcal{N}$. Since $\rho\ge 0$, these assumptions give $J(\rho)\succeq J_0\succ 0$ for every $\rho\in[0,1]^n$, so $J(\rho)$ is invertible and $V(\rho)$ is finite and well defined on the whole feasible set. The assumption $J_0\succ0$ is mild: any amount of historical or public data that identifies $\theta$, however weak, satisfies it, and in the absence of such data it can be read as a weak regularizing prior.

The design of each firm's experiments enters through $J_j$. In our examples and experiments, with $d=2$, firm $j$'s experiments mainly vary the covariates along a unit direction $u_j$, with a smaller variation along the perpendicular direction $v_j$:
\begin{equation}
J_j \;=\; \gamma_j\big(u_ju_j^\top + \kappa\, v_jv_j^\top\big),
\label{eq:design}
\end{equation}
where $\gamma_j>0$ measures the data volume of firm $j$ (relative to the noise level) and $\kappa\in[0,1]$ the relative strength of the secondary variation. Two firms with the same main direction contribute nearly redundant information; two firms with orthogonal directions complement each other. Our theoretical results do not rely on this specific form; they hold for any information matrices.

\paragraph{Revenue.} If firm $j$ operated its whole capacity regularly, it would earn revenue $R_j>0$ per period; with experimentation fraction $\rho_j$ it earns $(1-\rho_j)R_j$. Thus $R_j$ is the opportunity cost of experimentation.

\paragraph{Utilities and welfare.} Let $\lambda>0$ be the value, in revenue units, of one nat of information, for example the expected profit improvement from better-informed decisions. The pooled estimate is available to all members, so each firm receives the full value of information:
\begin{equation}
u_j(\rho) \;=\; (1-\rho_j)\,R_j \;+\; \lambda\, V(\rho).
\label{eq:utility}
\end{equation}
Each firm's revenue term is private while the information term is shared, so the interaction is a public-goods game. Summing over firms, the social welfare is
\begin{equation}
W(\rho) \;=\; \sum_{k}(1-\rho_k)R_k \;+\; n\lambda\,V(\rho),
\label{eq:welfare}
\end{equation}
and a \emph{social optimum} is an allocation that maximizes $W$. Only the ratio of $\lambda$ to the revenues matters: doubling $\lambda$ is equivalent to halving all revenues. We assume complete information, i.e., the $R_j$ and $J_j$ are known within the consortium (Section~\ref{sec:discussion} discusses relaxing this).

\paragraph{The source of inefficiency.} Comparing~\eqref{eq:utility} and~\eqref{eq:welfare} already reveals the core of the problem. The consortium as a whole weighs the shared estimate by $n\lambda$, because all $n$ firms benefit from it. Each individual firm weighs it by $\lambda$ only, because it bears its own experimentation cost but ignores the benefit to the other $n-1$ firms. We show below that this single difference is the source of all the inefficiency.

\begin{table}[t]
\centering
\caption{Notation.}
\label{tab:notation}
\begin{tabular}{@{}ll@{}}
\toprule
Symbol & Meaning \\
\midrule
$\mathcal{N}=\{1,\dots,n\}$ & set of firms \\
$d$ & number of estimated parameters (dimension of $\theta$) \\
$\rho_j\in[0,1]$ & fraction of capacity firm $j$ devotes to experiments \\
$R_j$ & revenue of firm $j$ under regular operation of its whole capacity \\
$J_0$, $J_j$ & prior FIM; FIM of firm $j$ with full experimentation \\
$J(\rho)$ & pooled FIM, $J_0+\sum_k\rho_kJ_k$ \\
$V(\rho)$ & value of information, $\log\det J(\rho)$ \\
$\lambda$ & value of one nat of information, in revenue units \\
$u_j$, $W$, $\Phi$ & utility of firm $j$; social welfare; potential \\
$m_j(\rho)$ & marginal information of firm $j$, $\mathrm{tr}(J(\rho)^{-1}J_j)$ \\
$\tau_j$ & payment to firm $j$ under the mechanism \\
\bottomrule
\end{tabular}
\end{table}

\paragraph{Marginal information.} One quantity governs all results below: the \emph{marginal information} of firm $j$,
\begin{equation}
m_j(\rho) \;=\; \mathrm{tr}\!\big(J(\rho)^{-1}J_j\big),
\label{eq:marginal}
\end{equation}
which is the increase in $V$ per unit of additional experimentation by firm $j$. It weights the information firm $j$ contributes by the \emph{current} uncertainty of the pooled estimate along the directions its experiments explore. A firm whose experiments explore the long axis of the uncertainty ellipsoid has large marginal information; one that explores an already well-resolved direction has little.

\section{Equilibrium Structure}
\label{sec:equilibrium}

Two properties of the information value drive the analysis; they are stated formally in Lemma~\ref{lem:V} and proved in Appendix~\ref{app:lemma}. First, experiments are \emph{substitutes}: the more the other firms experiment, the lower each firm's marginal information. This is the root of free-riding. Second, marginal information obeys a \emph{conservation law}: for every allocation,
\begin{equation}
\sum_{k}\rho_k\, m_k(\rho) \;<\; d .
\label{eq:conservation}
\end{equation}
In words, the capacity-weighted marginal information of the whole consortium can never exceed the number of parameters being estimated. Intuitively, once the uncertainty ellipsoid has shrunk in a direction, further data in that direction are worth little, and there are only $d$ directions to learn.

\begin{theorem}[Equilibrium structure]
\label{thm:potential}
Let $\Phi(\rho)=\sum_k(1-\rho_k)R_k+\lambda V(\rho)$, the social welfare in which the shared estimate is weighted by $\lambda$ instead of $n\lambda$.
\begin{enumerate}
\item[(i)] The game is an exact potential game with potential $\Phi$.
\item[(ii)] An allocation is a Nash equilibrium (NE) if and only if it maximizes $\Phi$ over $[0,1]^n$. Equilibria therefore exist and are the solutions of a convex optimization problem.
\item[(iii)] All NE induce the same pooled FIM $J^{\mathrm{NE}}$, hence the same estimation quality, the same total revenue and the same social welfare.
\item[(iv)] If the matrices $J_1,\dots,J_n$ are linearly independent, the NE is unique.
\end{enumerate}
\end{theorem}

\proofidea Each firm's utility differs from $\Phi$ only by the revenues of the other firms, which it does not control. Any change in a firm's own experimentation therefore changes its utility and $\Phi$ by the same amount, so equilibria are the allocations that $\Phi$ cannot improve, and since $\Phi$ is concave these are its maximizers. The pooled FIM is unique because $\log\det$ is strictly concave in the pooled matrix, even though it is not strictly concave in the allocation. The full proof is given in Appendix~\ref{app:pf-potential}. \qed

Condition (iv) can hold only for small consortia (at most three firms when $d=2$). For larger consortia, \emph{which} firms experiment may not be uniquely determined, but part (iii) shows that this ambiguity is immaterial: what the consortium knows at equilibrium is unique. The same reasoning applies to the social welfare $W$, so all social optima also share a unique pooled FIM $J^\star$.

\begin{proposition}[Who experiments]
\label{prop:who}
At any NE, with marginal information $m_j$:
\begin{itemize}
\item a firm that does not experiment ($\rho_j=0$) has $\lambda m_j\le R_j$;
\item a firm that experiments partially ($0<\rho_j<1$) has $\lambda m_j=R_j$;
\item a firm that experiments fully ($\rho_j=1$) has $\lambda m_j\ge R_j$.
\end{itemize}
The same holds at any social optimum, with $\lambda$ replaced by $n\lambda$.
\end{proposition}

\proofidea These are the optimality conditions for maximizing $\Phi$ (respectively $W$): the marginal value of experimentation, $\lambda m_j$, is compared with its marginal cost, $R_j$. The full proof is given in Appendix~\ref{app:pf-who}. \qed

A firm thus experiments when the information it adds \emph{per unit of forgone revenue}, $m_j/R_j$, is large enough. Two consequences follow. First, experimentation is done by firms whose regular operation is least profitable \emph{or} whose experimental directions complement the others', and not simply by the largest firms. Second, the equilibrium threshold is $n$ times stricter than the socially optimal one, because each firm ignores the benefit of its experiments to the other $n-1$ firms.

\subsection{Two Illustrative Instances}
\label{sec:examples}

Two instances with $n=2$ firms and $d=2$ parameters make the role of geometry explicit. In both, the prior is weak, $J_0=\varepsilon I$, the revenues are equal, $R_1=R_2=R$, and each firm's experiments vary a single direction with information gain $g$ (the case $\kappa=0$ of~\eqref{eq:design}). We assume parameter values for which all solutions below lie strictly between $0$ and $1$.

\paragraph{Complementary experiments.} Firm 1 varies only the first covariate and firm 2 only the second, $J_1=g\,e_1e_1^\top$ and $J_2=g\,e_2e_2^\top$. Each firm is then the only source of information in its own direction, and Proposition~\ref{prop:who} gives
\begin{equation*}
\rho_j^{\mathrm{NE}}=\frac{\lambda}{R}-\frac{\varepsilon}{g},\qquad
\rho_j^{\star}=\frac{2\lambda}{R}-\frac{\varepsilon}{g},\qquad j=1,2.
\end{equation*}
The information in each direction is exactly twice as large at the optimum as at equilibrium, so the geometric-mean error variance is inflated by a factor $2=n$ at equilibrium. The NE is unique, as predicted by Theorem~\ref{thm:potential}(iv).

\paragraph{Aligned experiments.} Suppose instead that both firms vary the same covariate, $J_1=J_2=g\,e_1e_1^\top$. Only the total experimentation $\rho_1+\rho_2$ matters, and every allocation with
\begin{equation*}
\rho_1+\rho_2=\frac{\lambda}{R}-\frac{\varepsilon}{g}
\end{equation*}
is an equilibrium: the set of NE is a whole segment, but all of them lead to the same pooled estimate, as stated by Theorem~\ref{thm:potential}(iii). The optimum doubles the information in the first direction, while the second direction is learned by nobody in either case, so the geometric-mean error variance is inflated by only $\sqrt{2}$.

The two instances bracket the behaviour of general consortia. Free-riding costs most when the firms' contributions are complementary, so that every direction depends on a single contributor; it costs less when contributions overlap. Random consortia, studied in Section~\ref{sec:experiments}, lie between these extremes.

\subsection{Decentralized Computation}

\begin{theorem}[Best-response dynamics]
\label{thm:br}
Assume $J_j\neq 0$ for all $j$. Suppose firms update one at a time, each choosing the experimentation fraction that maximizes its own utility given the others' current choices. Then each such best response is unique and computable by bisection, the potential $\Phi$ never decreases, and every limit point of the sequence of allocations is an NE.
\end{theorem}

\proofidea By Theorem~\ref{thm:potential}(i), a firm's best response is exactly a step that maximizes $\Phi$ along that firm's coordinate. The procedure is therefore coordinate ascent on a concave function with unique coordinate maximizers, whose convergence is classical~\cite{bertsekas1999nonlinear}. The full proof is given in Appendix~\ref{app:pf-br}. \qed

The dynamics are decentralized in the sense relevant to consortia: to best-respond, firm $j$ only needs the pooled FIM, which the consortium shares together with the pooled estimate, and its own $J_j$ and $R_j$.

\paragraph{Implementation.} Algorithm~\ref{alg:br} summarizes the dynamics. The weight $\omega$ equals $\lambda$ for the game and $n\lambda$ for the payment mechanism of Section~\ref{sec:mechanism}, so the same routine computes both equilibria and social optima. Firm $j$ removes its own contribution from the pooled FIM, giving $J_{-j}$, and then searches for the experimentation level $x\in[0,1]$ at which its marginal payoff
\begin{equation*}
f_j(x)\;=\;-R_j+\omega\,\mathrm{tr}\big((J_{-j}+xJ_j)^{-1}J_j\big)
\end{equation*}
vanishes. Since $f_j$ is decreasing, bisection applies. One sweep over all firms costs $O(n\,d^3\log(1/\epsilon))$ for accuracy $\epsilon$; since the number of parameters $d$ is typically small, the cost is essentially linear in the consortium size.

\begin{algorithm}[t]
\DontPrintSemicolon
\SetKwInOut{Input}{Input}
\SetKwInOut{Output}{Output}
\caption{Cyclic best-response dynamics}
\label{alg:br}
\Input{prior $J_0$; matrices $J_j$ and revenues $R_j$, $j\in\mathcal{N}$; weight $\omega$ ($\omega=\lambda$ for the game, $\omega=n\lambda$ for the mechanism); tolerance $\epsilon$}
\Output{allocation $\rho$ (an NE if $\omega=\lambda$, a social optimum if $\omega=n\lambda$)}
$\rho\gets 0$;\quad $J\gets J_0$;\quad $\mathit{converged}\gets\mathrm{false}$\;
\While{\textbf{not} $\mathit{converged}$}{
  $\rho^{\mathrm{old}}\gets\rho$ \tcp*{allocation before this sweep}
  \For{$j=1,\dots,n$}{
    $J_{-j}\gets J-\rho_jJ_j$ \tcp*{remove own contribution}
    \uIf{$f_j(0)\le 0$}{$\rho_j\gets 0$\;}
    \uElseIf{$f_j(1)\ge 0$}{$\rho_j\gets 1$\;}
    \Else{$\rho_j\gets$ root of $f_j$ on $(0,1)$, found by bisection\;}
    $J\gets J_{-j}+\rho_jJ_j$ \tcp*{update the shared pooled FIM}
  }
  $\mathit{converged}\gets\big(\max_j|\rho_j-\rho_j^{\mathrm{old}}|\le\epsilon\big)$ \tcp*{test after a full sweep}
}
\KwRet{$\rho$}\;
\end{algorithm}

\section{The Price of Free-Riding}
\label{sec:poa}

\begin{theorem}[Experimentation does not scale with the consortium]
\label{thm:freeride}
At every NE, the total revenue given up for experimentation satisfies
\begin{equation}
\sum_{k}\rho^{\mathrm{NE}}_k R_k \;<\;\lambda d,
\label{eq:freeride}
\end{equation}
whatever the number of firms. At every social optimum, $\sum_k\rho^\star_kR_k<n\lambda d$.
\end{theorem}

\proofidea At equilibrium, a firm experiments only to the extent that the value of its information covers its cost, i.e., $\rho_kR_k\le\lambda\rho_km_k$ for every firm (Proposition~\ref{prop:who}). Summing over firms and applying the conservation law~\eqref{eq:conservation} gives the cap. The full proof is given in Appendix~\ref{app:pf-freeride}. \qed

No matter how many firms there are, what their designs are or how different their revenues are, the revenue the consortium gives up for experimentation at equilibrium is capped by $\lambda d$. As the consortium grows, the share of capacity devoted to experimentation therefore vanishes: new members add no experimentation effort at the margin, they simply free-ride on the firms already experimenting.

How much estimation quality does this cost? We summarize estimation quality by the geometric mean of the error variances along the principal axes of the uncertainty ellipsoid, which is the natural scale-free summary under the D-optimal criterion. We call the ratio of this quantity at equilibrium to its value at the optimum the \emph{D-CRB inflation}:
\begin{equation}
\text{D-CRB inflation} \;=\; \Big(\frac{\det J^{\star}}{\det J^{\mathrm{NE}}}\Big)^{1/d}.
\label{eq:gm}
\end{equation}
A value of $2$ means that, on average over the principal directions, the equilibrium's error variance is twice the optimal one.

\begin{theorem}[Price of anarchy in experimentation]
\label{thm:poa}
For any NE and any social optimum, the D-CRB inflation is at most $e\,n$. Conversely, for every $n$ and $d$ there are instances in which it equals $n$.
\end{theorem}

\proofidea Compare the equilibrium with a benchmark allocation in which every firm experiments $n$ times less than at the optimum, which matches the fact that each firm values information $n$ times less than the consortium does. Because equilibria maximize $\Phi$, the equilibrium is at least as good as this benchmark, up to a revenue difference that the free-riding cap bounds; this contributes the factor $e$. Scaling all experimentation down by $n$ worsens the D-CRB by at most a factor $n$. For the lower bound, take identical firms that are each equally informative in every direction; then the factor $n$ is attained exactly. The full proof is given in Appendix~\ref{app:pf-poa}. \qed

The bound is notable for what it does \emph{not} depend on: the experimental designs, the prior, the revenues and the value of information all drop out. The worst-case loss is driven purely by the number of firms sharing the public good, and it is unbounded as consortia get larger. The complementary instance of Section~\ref{sec:examples} is the case $n=2$ of the worst case, while the aligned instance shows that the bound is far from attained when the firms' information overlaps.

\begin{remark}[Several models]
If the consortium estimates several independent models, for instance demand models for different product categories, with $d_1,\dots,d_T$ parameters each and value equal to the sum of their D-optimal criteria, all results hold with $d$ replaced by $d_1+\dots+d_T$.
\end{remark}

\section{Restoring Efficiency}
\label{sec:mechanism}

The inefficiency stems from each firm internalizing only a $1/n$ share of the value it creates. We therefore pay each firm the value its experimentation creates for the \emph{other} firms, measured as a marginal contribution in the spirit of Groves~\cite{groves1973incentives} and of the wonderful-life utility~\cite{wolpert2001optimal}:
\begin{equation}
\tau_j(\rho) \;=\; (n-1)\,\lambda\,\big[V(\rho)-V(0,\rho_{-j})\big],
\label{eq:transfer}
\end{equation}
where $V(0,\rho_{-j})$ is the value of the pooled estimate without firm $j$'s experiments. Each firm's payoff becomes $u_j+\tau_j$.

\begin{theorem}[Marginal-contribution payment]
\label{thm:mech}
Under the payment~\eqref{eq:transfer}:
\begin{enumerate}
\item[(i)] the equilibria are exactly the social optima, and all of them lead to the optimal pooled FIM $J^\star$;
\item[(ii)] the best-response dynamics of Theorem~\ref{thm:br} converge to social optima;
\item[(iii)] payments are non-negative, and each firm can compute its own payment from the shared pooled FIM and its own contribution only, as $\tau_j=-(n-1)\lambda\log\det\big(I-\rho_jJ^{-1}J_j\big)$;
\item[(iv)] the total payment is at most a fraction $(n-1)/n$ of the value of the information generated by experimentation, $n\lambda\big(V(\rho)-V(0)\big)$.
\end{enumerate}
\end{theorem}

\proofidea With the payment, each firm's payoff differs from the social welfare $W$ only by terms it does not control, so $W$ plays the role that $\Phi$ played before and the results of Section~\ref{sec:equilibrium} apply with $n\lambda$ in place of $\lambda$. Part (iv) follows from diminishing returns: the sum of the firms' individual marginal contributions never exceeds their joint contribution. The full proof is given in Appendix~\ref{app:pf-mech}. \qed

\paragraph{Example.} In the complementary instance of Section~\ref{sec:examples}, removing firm~1 only removes the information in the first direction, so its payment is $\tau_1=\lambda\log(1+g\rho_1/\varepsilon)$. With this payment, firm~1 chooses $\rho_1^\star=2\lambda/R-\varepsilon/g$, the socially optimal level. In the aligned instance, each firm is paid only for the value of its contribution \emph{given} the other's, which is smaller than its stand-alone value; this is how the payment avoids paying twice for the same information.

Part (iii) matters for implementation: no firm needs to know the others' experimental designs, only the pooled FIM, which the consortium maintains anyway. Part (iv) means that the consortium always pays less than the additional value the experimentation generates, so the payment leaves a positive net surplus to the consortium as a whole.

\begin{remark}[Budget balance]
Budget balance in every state is impossible for Groves-type schemes in general~\cite{green1977characterization}. Under complete information, however, a consortium manager who can compute a social optimum $\rho^\star$ can charge each firm a fixed fee $F_j=\tau_j(\rho^\star)$. Fixed fees do not change incentives, and the budget is exactly balanced at $\rho^\star$. The decentralized payment~\eqref{eq:transfer} is preferable when no central entity solves the optimization problem.
\end{remark}

\section{Computational Study}
\label{sec:experiments}

\paragraph{Setup.} We estimate $d=2$ parameters, for instance the price and promotion coefficients of a demand model. We consider consortia of $n=2,4,6,8,12,16,20,24$ and $32$ firms and draw 200 random instances for each size. Each firm's information matrix follows~\eqref{eq:design}: the main direction $u_j$ has an angle drawn uniformly in $[0,\pi)$, the data volume $\gamma_j$ is uniform in $[0.1,1]$, and $\kappa=0.1$. The prior is $J_0=10^{-2}I$, representing weak historical information. Revenues $R_j$ are uniform in $[1,5]$, and $\lambda=1.5$, so that $\lambda d=3$ revenue units. We compute equilibria with Algorithm~\ref{alg:br} ($\omega=\lambda$) and social optima with the same algorithm under the payment mechanism ($\omega=n\lambda$); for $d=2$ each best response has a closed form. Both dynamics stop when no firm's choice changes by more than $10^{-9}$, and in every run the optimality conditions were satisfied to within $2\times10^{-8}$.

We use two baselines that require no coordination: a \emph{uniform} allocation in which every firm devotes $30\%$ of its capacity to experiments, and a \emph{matched uniform} allocation in which every firm devotes the same fraction, chosen so that the total revenue equals that of the mechanism. The second baseline isolates the value of assigning experiments to the right firms, for a given total sacrifice. We report three metrics: the D-CRB inflation~\eqref{eq:gm}, which is the quantity bounded by Theorem~\ref{thm:poa}; the estimation error bound $\sqrt{\mathrm{tr}\,J^{-1}}$, a lower bound on the root-mean-square error of any unbiased estimator of $\theta$; and the total revenue $\sum_k(1-\rho_k)R_k$.

\paragraph{Tightness check.} On the symmetric worst-case instance of Theorem~\ref{thm:poa} ($J_k=0.05I$, $R_k=4$), the measured D-CRB inflation equals $n$ to machine precision for $n\in\{2,4,8,16,32\}$.

\begin{figure}[t]
\centering
\includegraphics[width=0.8\textwidth]{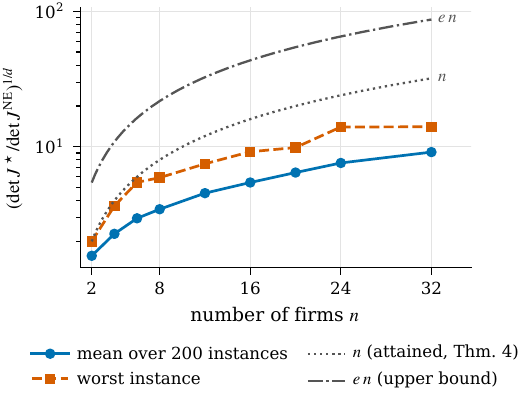}
\caption{D-CRB inflation $(\det J^\star/\det J^{\mathrm{NE}})^{1/d}$ versus consortium size, over 200 random instances per $n$ (logarithmic scale). The mean and the worst instance grow steadily with $n$ but stay below the attained value $n$ and the upper bound $e\,n$ of Theorem~\ref{thm:poa}.}
\label{fig:ratio}
\end{figure}

\paragraph{Free-riding and the price of anarchy.} Fig.~\ref{fig:ratio} shows the D-CRB inflation. Its mean grows from 1.53 for $n=2$ to 9.19 for $n=32$, and the worst instance reaches 16.1 at $n=32$, below both $n$ and the $e\,n$ bound. Random instances are heterogeneous, so many firms either do not experiment at all or experiment fully, and the inflation grows more slowly than in the symmetric worst case. Theorem~\ref{thm:freeride} is visible directly: over all 1{,}800 random instances, the revenue sacrificed for experimentation at equilibrium never exceeded 2.97, just under $\lambda d=3$, whereas at the optimum it grew from 7.5 ($n=4$) to 54.0 ($n=32$) on average. At equilibrium, only 1.6 firms experiment on average for $n=2$ and 2.8 for $n=32$; at the optimum, these numbers are 1.9 and 20.6.

\begin{table}[t]
\centering
\caption{Averages over 200 random instances per $n$. Revenue: total revenue $\sum_k(1-\rho_k)R_k$. Error: estimation error bound $\sqrt{\mathrm{tr}\,J^{-1}}$ for the equilibrium (NE), the mechanism (Mech.), the uniform $30\%$ allocation (Unif.) and the uniform allocation with the same revenue as the mechanism (Match). Ratio: D-CRB inflation. Payment: $\sum_j\tau_j$ divided by the value of information $n\lambda(V-V(0))$ at the optimum.}
\label{tab:results}
\footnotesize
\setlength{\tabcolsep}{3.2pt}
\begin{tabular}{@{}rcccccccccc@{}}
\toprule
& \multicolumn{3}{c}{Revenue} & \multicolumn{4}{c}{Error} & \multicolumn{2}{c}{Ratio} & \\
\cmidrule(lr){2-4}\cmidrule(lr){5-8}\cmidrule(lr){9-10}
$n$ & NE & Mech. & Unif. & NE & Mech. & Unif. & Match & mean & max & Payment \\
\midrule
4  & 9.2  & 4.4  & 8.3  & 2.59 & 1.68 & 2.68 & 1.90 & 2.28 & 3.94  & 0.27 \\
8  & 21.2 & 9.7  & 16.7 & 2.12 & 1.10 & 1.77 & 1.28 & 3.60 & 6.82  & 0.21 \\
16 & 45.6 & 21.2 & 33.8 & 1.82 & 0.75 & 1.21 & 0.90 & 5.68 & 9.06  & 0.18 \\
32 & 93.1 & 41.9 & 67.1 & 1.60 & 0.52 & 0.84 & 0.62 & 9.19 & 16.14 & 0.15 \\
\bottomrule
\end{tabular}
\end{table}

\begin{figure}[t]
\centering
\includegraphics[width=\textwidth]{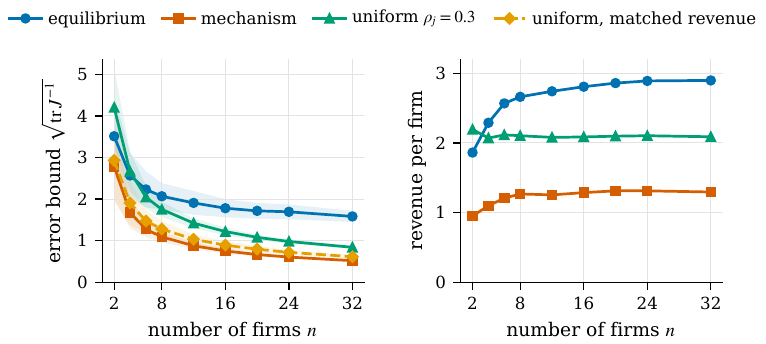}
\caption{Left: estimation error bound (mean $\pm$ standard deviation over 200 instances). Right: revenue per firm. The mechanism reduces the error bound of the equilibrium by a factor of three at $n=32$, at the cost of a larger revenue sacrifice; for the same total revenue, it achieves a lower error bound than a uniform allocation.}
\label{fig:error}
\end{figure}

\paragraph{The mechanism.} Table~\ref{tab:results} and Fig.~\ref{fig:error} compare the allocations. The equilibrium keeps most of the revenue, but its estimation error bound decreases only slowly with $n$, from 2.59 at $n=4$ to 1.60 at $n=32$; for $n\ge6$ it is even worse than the uninformed uniform allocation. The mechanism reduces the error bound by a factor of 1.5 at $n=4$, more than halves it for $n\ge12$, and reduces it by a factor of 3.1 at $n=32$. It does so by sacrificing more revenue, which is the efficient choice by construction: in social welfare~\eqref{eq:welfare}, the mechanism improves on the equilibrium by 160 revenue units on average at $n=32$, and on the uniform allocation by 68 units. The comparison with the matched uniform allocation isolates the value of targeting: for the same total revenue, the mechanism's error bound is 12\% lower at $n=4$ and 16\% lower at $n=16$ and $n=32$, because it assigns experiments to the firms whose designs are most informative and whose capacity is cheapest, instead of spreading them evenly. The total payment never exceeds the $(n-1)/n$ bound of Theorem~\ref{thm:mech}(iv), which is attained when a single firm experiments; on average it is 31\% of the value of information created at $n=2$ and falls to 15\% at $n=32$.

\begin{figure}[t]
\centering
\includegraphics[width=\textwidth]{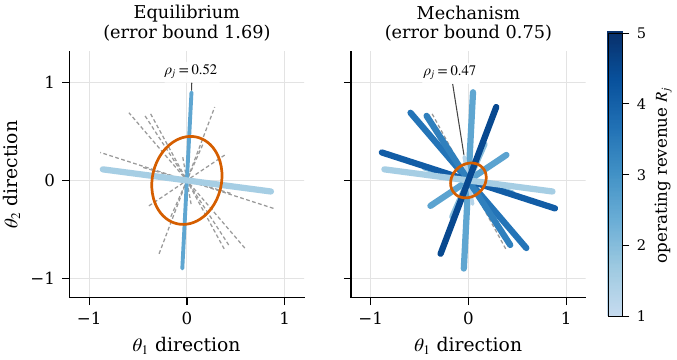}
\caption{One consortium with $n=12$ firms. Each segment shows a firm's main experimental direction $u_j$ in parameter space, with length proportional to its data volume $\gamma_j$ and color indicating its revenue $R_j$; experimenting firms are labeled with $\rho_j$ and drawn with width proportional to $\rho_j$, non-experimenting firms are dashed. The ellipse is the CRB ellipsoid of the pooled estimate, drawn at the same scale in both panels. At equilibrium (left) two firms experiment; under the mechanism (right) ten firms experiment, and the error bound drops from 1.74 to 0.74.}
\label{fig:snapshot}
\end{figure}

\paragraph{Who experiments.} Fig.~\ref{fig:snapshot} illustrates Proposition~\ref{prop:who}. At equilibrium, the firm with the largest data volume and one of the lowest revenues ($\gamma_j=0.99$, $R_j=1.59$) experiments with its whole capacity, a second firm devotes 49\% of its capacity, and all other firms free-ride. Under the mechanism, nine firms experiment fully and one partially, so that the explored directions cover the parameter space and the uncertainty ellipse shrinks in every direction. The two firms that still do not experiment are those with the smallest data volumes ($\gamma_j=0.14$ and $0.13$) combined with high revenues ($R_j=4.88$ and $3.47$): their information is worth less than the revenue they would forgo, even after accounting for the benefit to the whole consortium.

\paragraph{Sensitivity.} To test whether the results depend on the specific design distribution, we repeated the experiment at $n=16$ with 200 new instances per setting, (a) concentrating the main directions in an interval of width $s\pi$ for $s\in\{0.1,0.25,0.5,1\}$, and (b) varying the secondary variation $\kappa\in\{0,0.1,0.5,1\}$. The mean D-CRB inflation stayed between 5.44 and 5.55 in (a) and between 5.55 and 5.62 in (b), and the mechanism reduced the error bound of the equilibrium by a factor between 2.32 and 2.42 in all settings. The efficiency loss is therefore driven mainly by the number of firms, as Theorem~\ref{thm:poa} suggests, and only weakly by the distribution of designs.

\paragraph{Convergence.} Best-response dynamics converged in all runs. The mechanism dynamics took between 3.9 and 7.8 sweeps on average across consortium sizes; the equilibrium dynamics took between 8 and 38 sweeps on average but occasionally needed up to a few thousand sweeps to reach our strict $10^{-9}$ tolerance, because several firms can be nearly indifferent between experimenting and not (the non-uniqueness discussed after Theorem~\ref{thm:potential}). Consistent with Theorem~\ref{thm:potential}(iii), the estimation quality and welfare are reached long before the allocation itself settles.

\section{Managerial Implications and Limitations}
\label{sec:discussion}

\paragraph{Managerial implications.} The results have three practical consequences for consortia, data-sharing agreements and platforms that pool data generated by independent firms. First, adding members to a consortium does not increase the revenue that the members are willing to give up for experimentation beyond the cap of Theorem~\ref{thm:freeride}; new members improve the pooled estimate at equilibrium only insofar as they offer more informative designs or cheaper capacity. Second, experimentation should not be spread uniformly: for the same total revenue, a targeted allocation achieves a substantially lower error bound, because it exploits differences in what firms can explore and in what it costs them. Third, the information required to implement the payment is modest: each firm needs only the pooled FIM, which the consortium computes in any case to produce its estimate, and its own design.

\paragraph{Other applications.} The analysis uses only the additivity of Fisher information and the properties of the D-optimal criterion, so it applies wherever independent agents contribute costly observations to a shared estimate. Examples include independent operators of sensor networks who contribute measurements to a common environmental or traffic map, and wireless devices that divide their time between communication and sensing in integrated sensing and communication systems~\cite{liu2022isac}.

\paragraph{Limitations.} Our model is deliberately stylized to expose the strategic core of collaborative data acquisition. We assume complete information; if the revenues $R_j$ are private, the payment~\eqref{eq:transfer} can be complemented with a Groves-style term to make truthful reporting dominant, at the price of budget balance~\cite{green1977characterization}. We treat the designs $J_j$ as given; if firms can also choose \emph{which} covariates to vary, the marginal-information term suggests that they will tend to duplicate the directions that are cheapest for them, which is an interesting direction for future work. The cost of experimentation is linear in capacity; concave revenue models preserve the potential-game structure, while the free-riding cap needs to be restated through the corresponding optimality conditions. Finally, the CRB is an asymptotic benchmark; with small samples, the error of practical estimators can exceed it, but the D-optimal criterion remains the standard proxy in experimental design~\cite{pukelsheim2006optimal}.

\section{Conclusion}
\label{sec:conclusion}

We studied a decentralized resource-allocation problem in which self-interested firms divide their capacity between regular operation and experiments whose data are pooled into a shared estimate. The pooled estimate is a public good: each firm bears the revenue cost of its own experiments, while the resulting information benefits all members. Unlike a standard public good, the value of a contribution depends on the design of the firm's experiments and on the information already available, which we captured with the D-optimal criterion of the pooled Fisher information.

The resulting game has a simple structure. Its equilibria solve a convex program, and although several equilibrium allocations may exist, they all lead to the same pooled estimate and the same social welfare. At every equilibrium, the total revenue sacrificed for experimentation is capped independently of the number of firms, whereas the socially optimal sacrifice can grow linearly with it, as it does in our computational study. As a result, the estimation error at equilibrium can exceed its optimal value by a factor that grows with the number of firms: at most $e\,n$, and a factor $n$ is attained. The marginal-contribution payment we proposed removes this inefficiency: each firm can compute it from the pooled FIM and its own design, its equilibria coincide with the social optima, and it always costs less than the value of information it generates. A computational study with heterogeneous designs, data volumes and revenues is consistent with these results.

Several directions remain open. Relaxing the complete-information assumption leads to a mechanism-design problem in which truthful reporting of costs must be reconciled with budget balance. Allowing firms to choose their designs couples the capacity allocation with the choice of covariates. Finally, extending the analysis to dynamic settings, in which the pooled estimate is updated and used for decisions over time, would connect the present static results with the literature on learning and strategic experimentation.

\begin{credits}
\subsubsection{\ackname} The authors used Claude  (Anthropic)~\cite{anthropic2026claude}
to restructure the presentation of this manuscript  and to edit the language. All models, results, proofs
and experiments were developed by the authors, who reviewed and verified all
text and take full responsibility for the content.

I also acknowledge the financial support provided by the Prime Minister’s Research Fellowship (PMRF), Government of India, throughout my doctoral research. This fellowship has been instrumental in supporting my research activities and academic development. I sincerely thank the Government of India and the PMRF scheme for providing this valuable opportunity and support.
\end{credits}

\bibliographystyle{splncs04}
\bibliography{refs}

\begin{thebibliography}{10}
\providecommand{\url}[1]{\texttt{#1}}
\providecommand{\urlprefix}{URL }
\providecommand{\doi}[1]{https://doi.org/#1}

\bibitem{anthropic2026claude}
{Anthropic}: Claude {Opus} 5.5. Large language model, \url{https://claude.ai} (2026), accessed October 2026

\bibitem{bergemann2019markets}
Bergemann, D., Bonatti, A.: Markets for information: An introduction. Annual Review of Economics  \textbf{11},  85--107 (2019)

\bibitem{bergstrom1986private}
Bergstrom, T., Blume, L., Varian, H.: On the private provision of public goods. Journal of Public Economics  \textbf{29}(1),  25--49 (1986)

\bibitem{bertsekas1999nonlinear}
Bertsekas, D.P.: Nonlinear Programming. Athena Scientific, Belmont, MA, 2nd edn. (1999)

\bibitem{besbes2009dynamic}
Besbes, O., Zeevi, A.: Dynamic pricing without knowing the demand function: Risk bounds and near-optimal algorithms. Operations Research  \textbf{57}(6),  1407--1420 (2009)

\bibitem{bian2017guaranteed}
Bian, A.A., Mirzasoleiman, B., Buhmann, J.M., Krause, A.: Guaranteed non-convex optimization: Submodular maximization over continuous domains. In: Proceedings of the 20th International Conference on Artificial Intelligence and Statistics (AISTATS) (2017)

\bibitem{denboer2015dynamic}
den Boer, A.V.: Dynamic pricing and learning: Historical origins, current research, and new directions. Surveys in Operations Research and Management Science  \textbf{20}(1),  1--18 (2015)

\bibitem{bolton1999strategic}
Bolton, P., Harris, C.: Strategic experimentation. Econometrica  \textbf{67}(2),  349--374 (1999)

\bibitem{boyd2004convex}
Boyd, S., Vandenberghe, L.: Convex Optimization. Cambridge University Press (2004)

\bibitem{chaloner1995bayesian}
Chaloner, K., Verdinelli, I.: Bayesian experimental design: A review. Statistical Science  \textbf{10}(3),  273--304 (1995)

\bibitem{green1977characterization}
Green, J., Laffont, J.J.: Characterization of satisfactory mechanisms for the revelation of preferences for public goods. Econometrica  \textbf{45}(2),  427--438 (1977)

\bibitem{groves1973incentives}
Groves, T.: Incentives in teams. Econometrica  \textbf{41}(4),  617--631 (1973)

\bibitem{joshi2009sensor}
Joshi, S., Boyd, S.: Sensor selection via convex optimization. IEEE Transactions on Signal Processing  \textbf{57}(2),  451--462 (2009)

\bibitem{kay1993estimation}
Kay, S.M.: Fundamentals of Statistical Signal Processing: Estimation Theory. Prentice Hall (1993)

\bibitem{keller2005strategic}
Keller, G., Rady, S., Cripps, M.: Strategic experimentation with exponential bandits. Econometrica  \textbf{73}(1),  39--68 (2005)

\bibitem{kohavi2020trustworthy}
Kohavi, R., Tang, D., Xu, Y.: Trustworthy Online Controlled Experiments: A Practical Guide to {A/B} Testing. Cambridge University Press (2020)

\bibitem{koutsoupias1999worst}
Koutsoupias, E., Papadimitriou, C.: Worst-case equilibria. In: Proceedings of the 16th Annual Symposium on Theoretical Aspects of Computer Science (STACS). pp. 404--413 (1999)

\bibitem{lindley1956measure}
Lindley, D.V.: On a measure of the information provided by an experiment. The Annals of Mathematical Statistics  \textbf{27}(4),  986--1005 (1956)

\bibitem{liu2022isac}
Liu, F., Cui, Y., Masouros, C., Xu, J., Han, T.X., Eldar, Y.C., Buzzi, S.: Integrated sensing and communications: Toward dual-functional wireless networks for {6G} and beyond. IEEE Journal on Selected Areas in Communications  \textbf{40}(6),  1728--1767 (2022)

\bibitem{marden2009cooperative}
Marden, J.R., Arslan, G., Shamma, J.S.: Cooperative control and potential games. IEEE Transactions on Systems, Man, and Cybernetics, Part B (Cybernetics)  \textbf{39}(6),  1393--1407 (2009)

\bibitem{mcmahan2017communication}
McMahan, B., Moore, E., Ramage, D., Hampson, S., Ag{\"u}era~y Arcas, B.: Communication-efficient learning of deep networks from decentralized data. In: Proceedings of the 20th International Conference on Artificial Intelligence and Statistics (AISTATS). pp. 1273--1282 (2017)

\bibitem{monderer1996potential}
Monderer, D., Shapley, L.S.: Potential games. Games and Economic Behavior  \textbf{14}(1),  124--143 (1996)

\bibitem{pukelsheim2006optimal}
Pukelsheim, F.: Optimal Design of Experiments. Classics in Applied Mathematics, SIAM, Philadelphia (2006)

\bibitem{rosen1965existence}
Rosen, J.B.: Existence and uniqueness of equilibrium points for concave n-person games. Econometrica  \textbf{33}(3),  520--534 (1965)

\bibitem{roughgarden2015intrinsic}
Roughgarden, T.: Intrinsic robustness of the price of anarchy. Journal of the ACM  \textbf{62}(5),  32:1--32:42 (2015)

\bibitem{varian1994solution}
Varian, H.R.: A solution to the problem of externalities when agents are well-informed. The American Economic Review  \textbf{84}(5),  1278--1293 (1994)

\bibitem{vetta2002nash}
Vetta, A.: Nash equilibria in competitive societies, with applications to facility location, traffic routing and auctions. In: Proceedings of the 43rd Annual IEEE Symposium on Foundations of Computer Science (FOCS). pp. 416--425 (2002)

\bibitem{wolpert2001optimal}
Wolpert, D.H., Tumer, K.: Optimal payoff functions for members of collectives. Advances in Complex Systems  \textbf{4}(2--3),  265--279 (2001)

\end{thebibliography}

\appendix
\section{Appendix}
\label{app:proofs}

\subsection{Properties of the Information Value}\label{app:lemma}

Throughout, $J=J(\rho)\succ0$ since $J_0\succ0$ and $J_k\succeq0$ (standing assumptions of Section~\ref{sec:model}).

\begin{lemma}[Properties of the information value]
\label{lem:V}
For all $\rho\in[0,1]^n$ and $j,k\in\mathcal{N}$:
\begin{enumerate}
\item[(a)] $\partial V/\partial\rho_j = m_j(\rho)\ge 0$ and $\partial^2 V/\partial\rho_j\partial\rho_k = -\mathrm{tr}\big(J^{-1}J_jJ^{-1}J_k\big)\le 0$.
\item[(b)] $V$ is concave on $[0,1]^n$. As a function of the pooled matrix $J$, $\log\det J$ is strictly concave on the positive-definite cone.
\item[(c)] $\sum_{k}\rho_k m_k(\rho) = d - \mathrm{tr}\big(J(\rho)^{-1}J_0\big) \in [0,d)$.
\item[(d)] $\sum_{j}\big[V(\rho)-V(0,\rho_{-j})\big] \le V(\rho)-V(0)$, where $(0,\rho_{-j})$ sets $\rho_j=0$.
\end{enumerate}
\end{lemma}

\begin{proof}
(a) Using $d\log\det J=\mathrm{tr}(J^{-1}dJ)$ and $dJ^{-1}=-J^{-1}(dJ)J^{-1}$, with $\partial J/\partial\rho_j=J_j$, we get $\partial V/\partial\rho_j=\mathrm{tr}(J^{-1}J_j)$ and $\partial^2V/\partial\rho_j\partial\rho_k=-\mathrm{tr}(J^{-1}J_kJ^{-1}J_j)$. Let $A_j=J^{-1/2}J_jJ^{-1/2}\succeq 0$. Then $m_j=\mathrm{tr}(A_j)\ge0$ and $\mathrm{tr}(J^{-1}J_jJ^{-1}J_k)=\mathrm{tr}(A_jA_k)\ge 0$, since the trace of a product of two positive semidefinite matrices is non-negative.

(b) For $c\in\mathbb{R}^n$, $c^\top\nabla^2V\,c=-\mathrm{tr}\big((\sum_jc_jA_j)^2\big)\le 0$, because $\sum_jc_jA_j$ is symmetric. Strict concavity of $\log\det$ on the positive-definite cone is standard~\cite{boyd2004convex}.

(c) $\sum_k\rho_km_k=\mathrm{tr}\big(J^{-1}\sum_k\rho_kJ_k\big)=\mathrm{tr}\big(J^{-1}(J-J_0)\big)=d-\mathrm{tr}(J^{-1}J_0)$. The last trace is positive because $J^{-1}\succ0$ and $J_0\succ 0$, and at most $d$ because $J\succeq J_0$ implies $J^{-1/2}J_0J^{-1/2}\preceq I$.

(d) Let $\rho^{(j)}=(\rho_1,\dots,\rho_j,0,\dots,0)$, so that $V(\rho)-V(0)=\sum_j\big[V(\rho^{(j)})-V(\rho^{(j-1)})\big]$. Fix $j$ and define, for vectors $y$ with $y_j=0$, $g(y)=V(y+\rho_je_j)-V(y)$. For $k\neq j$,
\[
\frac{\partial g}{\partial y_k}=\int_0^{\rho_j}\frac{\partial^2V}{\partial\rho_k\partial\rho_j}(y+te_j)\,dt\le0
\]
by (a), so $g$ is non-increasing in every coordinate. Since $\rho^{(j-1)}\le(0,\rho_{-j})$ componentwise, $V(\rho^{(j)})-V(\rho^{(j-1)})=g(\rho^{(j-1)})\ge g(0,\rho_{-j})=V(\rho)-V(0,\rho_{-j})$. Summing over $j$ gives the claim.
\qed
\end{proof}

Lemma~\ref{lem:V}(c) gives the conservation law~\eqref{eq:conservation}.

\subsection{Proof of Theorem~\ref{thm:potential}}\label{app:pf-potential}

(i) $\Phi(\rho)-u_j(\rho)=\sum_{k\neq j}(1-\rho_k)R_k$ does not depend on $\rho_j$, so any unilateral deviation changes $u_j$ and $\Phi$ by the same amount~\cite{monderer1996potential}.

(ii) If $\rho$ maximizes $\Phi$, no unilateral deviation can increase $\Phi$, hence none can increase $u_j$, so $\rho$ is an NE. Conversely, let $\rho$ be an NE. For each $j$, $\rho_j$ maximizes the concave function $u_j(\cdot,\rho_{-j})$ over $[0,1]$, so it satisfies the one-dimensional KKT conditions for $\partial u_j/\partial\rho_j$. Since $\partial u_j/\partial\rho_j=\partial\Phi/\partial\rho_j$ and the box constraints are separable, these $n$ conditions are exactly the KKT conditions for maximizing $\Phi$ over $[0,1]^n$. $\Phi$ is concave (Lemma~\ref{lem:V}(b)) and the constraints are linear, so the KKT conditions are sufficient for global optimality. Existence follows from continuity of $\Phi$ on a compact set; the maximizer set of a concave function over a convex set is convex.

(iii) Let $\rho,\rho'$ be two NE with $J(\rho)\neq J(\rho')$, and $\bar\rho=(\rho+\rho')/2$. The linear part of $\Phi$ at $\bar\rho$ is the average of its values at $\rho,\rho'$, and $J(\bar\rho)=(J(\rho)+J(\rho'))/2$, so strict concavity of $\log\det$ (Lemma~\ref{lem:V}(b)) gives $\Phi(\bar\rho)>(\Phi(\rho)+\Phi(\rho'))/2=\max\Phi$, a contradiction. Hence $J$ and $V$ are common to all NE; since $\Phi$ is also common, so is $\sum_k(1-\rho_k)R_k$, and therefore $W$.

(iv) $J(\rho)=J(\rho')$ means $\sum_k(\rho_k-\rho'_k)J_k=0$, which forces $\rho=\rho'$ under linear independence. Since the space of symmetric $d\times d$ matrices has dimension $d(d+1)/2$, this requires $n\le d(d+1)/2$.
\qed

\subsection{Proof of Proposition~\ref{prop:who}}\label{app:pf-who}

These are the KKT conditions of Theorem~\ref{thm:potential}(ii), using $\partial\Phi/\partial\rho_j=-R_j+\lambda m_j$; for $W$, $\partial W/\partial\rho_j=-R_j+n\lambda m_j$.
\qed

\subsection{Proof of Theorem~\ref{thm:br}}\label{app:pf-br}

$\partial^2u_j/\partial\rho_j^2=-\lambda\,\mathrm{tr}(A_j^2)<0$ when $J_j\neq0$, so $u_j(\cdot,\rho_{-j})$ is strictly concave and has a unique maximizer on $[0,1]$; since $\partial u_j/\partial\rho_j=-R_j+\lambda m_j$ is strictly decreasing in $\rho_j$, the maximizer is $0$, $1$, or the unique root of this derivative, found by bisection. By Theorem~\ref{thm:potential}(i), each best response is an exact coordinate ascent step on $\Phi$, so $\Phi$ is non-decreasing. $\Phi$ is continuously differentiable on the box and each coordinate subproblem has a unique maximizer, so by the convergence theory of block coordinate ascent~\cite[Sec.~2.7]{bertsekas1999nonlinear} every limit point is a stationary point of $\Phi$ over $[0,1]^n$. By concavity, stationary points are maximizers, hence NE by Theorem~\ref{thm:potential}(ii).
\qed

\subsection{Proof of Theorem~\ref{thm:freeride}}\label{app:pf-freeride}

By Proposition~\ref{prop:who}, $\rho_kR_k\le\lambda\rho_km_k$ for every $k$: for $\rho_k=0$ both sides vanish, for interior $\rho_k$ equality holds, and for $\rho_k=1$ we have $R_k\le\lambda m_k$. Summing and applying Lemma~\ref{lem:V}(c) yields $\sum_k\rho_kR_k\le\lambda\big(d-\mathrm{tr}(J^{-1}J_0)\big)<\lambda d$. The optimum is identical with $n\lambda$ in place of $\lambda$.
\qed

\subsection{Proof of Theorem~\ref{thm:poa}}\label{app:pf-poa}

Since $\det(J^{-1})^{1/d}=e^{-V/d}$, the D-CRB inflation equals $e^{(V(\rho^\star)-V(\rho^{\mathrm{NE}}))/d}$, so it suffices to show $V(\rho^\star)-V(\rho^{\mathrm{NE}})\le d(1+\ln n)$.

\emph{Upper bound.} The allocation $\rho^\star/n$ lies in $[0,1]^n$. Since $\rho^{\mathrm{NE}}$ maximizes $\Phi$ (Theorem~\ref{thm:potential}),
\[
\sum_k(1-\rho^{\mathrm{NE}}_k)R_k+\lambda V(\rho^{\mathrm{NE}})\;\ge\;\sum_k\Big(1-\frac{\rho^\star_k}{n}\Big)R_k+\lambda V\!\Big(\frac{\rho^\star}{n}\Big),
\]
hence
\[
\lambda V(\rho^{\mathrm{NE}})\;\ge\;\lambda V\!\Big(\frac{\rho^\star}{n}\Big)+\sum_k\rho^{\mathrm{NE}}_kR_k-\frac1n\sum_k\rho^\star_kR_k
\;\ge\;\lambda V\!\Big(\frac{\rho^\star}{n}\Big)-\lambda d,
\]
where we dropped the non-negative middle term and used $\sum_k\rho^\star_kR_k<n\lambda d$ (Theorem~\ref{thm:freeride}). Next, $J(\rho^\star/n)=J_0+\frac1n\sum_k\rho^\star_kJ_k\succeq\frac1n J(\rho^\star)$ because $J_0\succeq J_0/n$, and $\log\det$ is monotone in the positive semidefinite order, so $V(\rho^\star/n)\ge V(\rho^\star)-d\ln n$. Combining the two inequalities and dividing by $\lambda$ gives the claim.

\emph{Tightness.} Let $J_0=\varepsilon I$, $J_k=gI$ and $R_k=R$ for all $k$, with $\varepsilon/g<\lambda d/R\le 1$. For the symmetric allocation $\rho_k=s/n$, $J=(\varepsilon+gs)I$ and $m_k=dg/(\varepsilon+gs)$. The interior condition $\lambda m_k=R$ of Proposition~\ref{prop:who} gives $\varepsilon+gs^{\mathrm{NE}}=g\lambda d/R$, which is feasible since $0<s^{\mathrm{NE}}=\lambda d/R-\varepsilon/g<n$. With $n\lambda$ in place of $\lambda$, $\varepsilon+gs^\star=gn\lambda d/R$, and $0<s^\star=n\lambda d/R-\varepsilon/g\le n$. Both allocations satisfy the KKT conditions and are therefore an NE and a social optimum; by Theorem~\ref{thm:potential}(iii) the pooled FIMs are the same for all NE and all optima. The ratio is $(\varepsilon+gs^\star)/(\varepsilon+gs^{\mathrm{NE}})=n$.
\qed

\subsection{Proof of Theorem~\ref{thm:mech}}\label{app:pf-mech}

(i) Let $\tilde u_j=u_j+\tau_j$. Then $\tilde u_j(\rho)=(1-\rho_j)R_j+n\lambda V(\rho)-(n-1)\lambda V(0,\rho_{-j})$, hence $W(\rho)-\tilde u_j(\rho)=\sum_{k\neq j}(1-\rho_k)R_k+(n-1)\lambda V(0,\rho_{-j})$, which is independent of $\rho_j$. So $W$ is an exact potential. $W$ is concave, and the argument of Theorem~\ref{thm:potential}(ii)--(iii) applies with $\Phi$ replaced by $W$.

(ii) Best responses in the mechanism maximize $(1-\rho_j)R_j+n\lambda V(\rho)$ over $\rho_j$; this is the setting of Theorem~\ref{thm:br} with $n\lambda$ in place of $\lambda$.

(iii) Non-negativity follows from $\partial V/\partial\rho_j\ge0$. Since $J(0,\rho_{-j})=J-\rho_jJ_j=J^{1/2}(I-\rho_jJ^{-1/2}J_jJ^{-1/2})J^{1/2}$, we get $V(\rho)-V(0,\rho_{-j})=-\log\det(I-\rho_jJ^{-1}J_j)$ by the multiplicative property of the determinant.

(iv) Multiply Lemma~\ref{lem:V}(d) by $(n-1)\lambda$.
\qed
\end{document}